%% file: main_final.tex
\documentclass[sigconf,screen,pbalance=true]{acmart}
\usepackage{xspace}
\usepackage{comment}
\hypersetup{colorlinks=true,citecolor=green,linkcolor=blue,urlcolor=black}
\usepackage[utf8]{inputenc}
\usepackage[T1]{fontenc}
\usepackage{textcomp}
\usepackage[shortlabels]{enumitem}
\usepackage[english]{babel}

\usepackage{amsmath, amssymb}
\usepackage{commath}
\usepackage{amsthm}
\usepackage{mathtools}

\usepackage{import}
\usepackage{xifthen}
\usepackage{pdfpages}
\usepackage{pgfplots}
\pgfplotsset{compat=1.16}
\usepackage{algorithm}
\usepackage{algpseudocode}
\usepackage{transparent}

\newtheorem{theorem}{Theorem}[section]
\newtheorem{definition}[theorem]{Definition}

\newtheorem{lemma}[theorem]{Lemma}

\newtheorem{corollary}[theorem]{Corollary}

\DeclareMathOperator*{\poly}{\mathrm{poly}}

\newcommand{\ov}{\overline}
\newcommand{\zo}{\{0,1\}}

\renewcommand{\epsilon}{\varepsilon}

\DeclareRobustCommand{\IP}{{\ensuremath{\sf IP}}\xspace}
\DeclareRobustCommand{\OV}{{\ensuremath{\sf OV}}\xspace}
\DeclareRobustCommand{\FNS}{{\ensuremath{\sf FNS}}\xspace}
\DeclareRobustCommand{\GSS}{{\ensuremath{\sf GSS}}\xspace}
\DeclareRobustCommand{\MinIP}{{\ensuremath{\sf Min\text{-}IP}}\xspace}
\DeclareRobustCommand{\MaxIP}{{\ensuremath{\sf Max\text{-}IP}}\xspace}
\DeclareRobustCommand{\NNS}{{\ensuremath{\sf NNS}}\xspace}

\newcommand{\eps}{\epsilon}

 \newcommand{\Shunhua}[1]{{\color{orange}[Shunhua: #1]}}
 \newcommand{\snote}[1]{{\color{violet}[styopa: #1]}}
 \newcommand{\aanote}[1]{{\color{red}$\ll$\textsf{#1 --Alex}$\gg$\marginpar{\tiny\bf AA}}}

 \renewcommand{\Shunhua}[1]{{}}
 \renewcommand{\snote}[1]{{}}
 \renewcommand{\aanote}[1]{{}}

\title[Approx. OV and Diameter Via Regularity Lemma]{Approximate Orthogonal Vectors and Diameter\texorpdfstring{\\}{ }via Regularity Lemma}
\titlenote{Work supported in part by NSF CCF2008733, and ONR N00014-22-1-2713. Shunhua Jiang was partially supported by the ERC Starting Grant \#101039914, Dr. Max R\"ossler, the Walter Haefner Foundation, and the ETH Z\"urich Foundation, and part of this work was done during her visit to the Simon Institute for the Theory of Computing, UC Berkeley.}
\author{Alexandr Andoni}
\affiliation{%
  \institution{Columbia University}
  \city{New York}
  \country{USA}
}
\author{Shunhua Jiang}
\affiliation{%
  \institution{ETH Z\"urich}
  \city{Z\"urich}
  \country{Switzerland}
}
\author{Stepan Zharkov}
\affiliation{%
  \institution{Columbia University}
  \city{New York}
  \country{USA}
}
\date{}
\setcopyright{cc}
\setcctype{by}
\acmDOI{10.1145/3798129.3800856}
\acmYear{2026}
\copyrightyear{2026}
\acmISBN{979-8-4007-2536-4/2026/06}
\acmConference[STOC '26]{Proceedings of the 58th Annual ACM Symposium on Theory of Computing}{June 22--26, 2026}{Salt Lake City, UT, USA}
\acmBooktitle{Proceedings of the 58th Annual ACM Symposium on Theory of Computing (STOC '26), June 22--26, 2026, Salt Lake City, UT, USA}
\acmSubmissionID{stoc26main-p734-p}
\received{2025-11-01}
\received[accepted]{2026-02-01}

\usepackage{balance}

\begin{document}
\begin{abstract}

    We develop algorithms for the approximate Orthogonal Vectors (\OV) and Diameter problems over the Hamming space. Prior work exhibited an intriguing sharp transition: for approximation factor $c=2$, the algorithms are simple and run in $\tilde O(nd)$ time; whereas already for $c=2-\delta$, the best known approach has been to reduce the problems to nearest neighbor search, leading to solutions with runtimes of the form $n^{1+\Omega(1)}$.
    
    Our algorithms solve $(2-\delta)$-approximate \OV and Diameter with runtimes of $n^{1+O(\delta)}$ and $n^{1+O(\sqrt{\delta})}$, respectively. The improvement also holds for the online (data structure) versions: online \OV and Furthest Neighbor Search (\FNS).  This is the first direct improvement for approximate \FNS  in the Hamming space since [Goel, Indyk, Varadarajan 2001].
    
    Our approach consists of two key steps. First, we define a ``heterogeneous'' pseudo-random instance of the problems and prove
    a structural lemma showing 
    that any such instance is solved by one of three simple algorithms. Second, we develop a specialized regularity lemma that allows one to reduce any arbitrary dataset to such a pseudo-random instance.
\end{abstract}



\maketitle

\aanote{}

\input{intro}
\input{tech}

\input{regularity-lemma}

\input{OV-algorithm}
\input{FNS-algorithm}
\bibliographystyle{ACM-Reference-Format} 
\bibliography{andoni}
\end{document}

%% file: intro.tex
\section{Introduction}

In the Orthogonal Vectors (\OV) problem, given two sets of points $P,Q\subset \zo^d$ of size $n$, the goal is to find a pair $p\in P, q\in Q$ such that $p\cdot q=0$. The \OV problem has emerged as a central problem in modern algorithm design and a cornerstone of Fine-Grained Complexity;
see, e.g., the ICM survey~\cite{virgi18-icm}, or
\cite{bringmann2019fine}. The reason for this problem's importance is twofold. On one hand, obtaining a runtime $\ll n^2$ is {\sf SETH}-hard, and thus would entail a faster than known (and faster than conjectured) algorithm for $k$-SAT. On the other hand, the hardness of \OV implies the hardness of numerous other central problems: from computing the edit distance \cite{BI15-edit}, to approximate nearest neighbor search \cite{rubinstein2018hardness}, to the Attention mechanism at the core of LLMs \cite{alman25iclr}. Furthermore, \OV has also been used as a ``hard problem''
for cryptographic applications, including its worst-case version \cite{ball2017average, cryptoeprint:2024/637}.

Given these connections, we are faced with the challenge of understanding when \OV admits better algorithms. One prominent research direction focuses on \OV in ``medium dimension'', where $d=\gamma\log n$ for a fixed constant $\gamma>1$ (we note that \OV problem is {\sf SETH}-hard in the regime when $\gamma$ tends to infinity). This line of research led to algorithms with runtimes of the form $O(n^{2-f(\gamma)})$ for some decreasing function $f(\gamma)$ \cite{awy14, cw16, acw16, alman2025average}. The best such algorithms are based on the polynomial method implemented with Fast Matrix Multiplication (FMM).

A parallel line of research focuses on the {\em online} counterpart of \OV, where we need to preprocess a dataset $P\subseteq \zo^d$ so that, later, for a given query $q\in \zo^d$, we can return a point $p\in P$ orthogonal to $q$. Algorithms for this version, in addition to being of interest on their own, also yield solutions for the (offline) \OV problem that avoid FMM, albeit producing a worse (smaller) $f(\gamma)$ than the FMM-based methods. Algorithms of this form include \cite{cip02,chan19,ajw25-ccFramework,gajulapalli2026online}.

Nonetheless, when $d=\omega(\log n)$, all the aforementioned algorithms do not yield any (polynomial) improvements over the na\"ive $n^2$ runtime. To further facilitate design of new \OV algorithms, a natural goal is to study relaxations of the problem.

\paragraph{Approximate Orthogonal Vectors.}
Motivated in part by the above goal, we study the approximate \OV problem. We focus on the online version, noting that the standard reduction immediately yields an offline algorithm as well.

\begin{definition}[Approximate online \OV]
Fix an approximation factor $c>1$. In the {\em $c$-approximate online \OV problem ($c$-\OV)}, we need to preprocess a dataset $P$ of $n$ vectors in $\zo^d$ for some $d>\log n$ so that given a query $q$ such that there exists $p^*\in P$ with $p^*\cdot q=0$, we return some $p\in P$ such that $p\cdot q\le (1-1/c)\cdot\frac{(\|p\|_1+\|q\|_1)}{2}$, or equivalently $\|p-q\|_1\ge \tfrac{\|p\|_1+\|q\|_1}{c}$.  
\end{definition}

This problem is tightly related to a number of other previously studied problems, most notably the Diameter and Furthest Neighbor Search (\FNS). They motivate the above approximation definition, and we discuss them next. Other related problems
include Gap Set Similarity (also discussed below),  Hopcroft's problem, and Max-\IP problems (discussed in Section~\ref{sec:related}).

\paragraph{Approximate Diameter (offline) and Furthest Neighbor Search (online) Problems.} 
In the $c$-approximate Diameter problem, given a set of points, the goal is to find two points such that the distance between them is at least a factor $1/c$ times the diameter of the set. The online version of approximate diameter is approximate Furthest Neighbor Search (\FNS) defined next.
\begin{definition}[Approximate \FNS]
Fix an approximation factor $c>1$. In the {\em $c$-approximate \FNS problem ($c$-\FNS)}, we need to preprocess a dataset $P$ of $n$ vectors in $\zo^d$ for some $d>\log n$ so that given a query $q$, we return some $p\in P$ such that $\|p-q\|_1\geq \tfrac{\max_{p' \in P}\|p'-q\|_1}{c}$. 
\end{definition}

Diameter and \FNS are classic problems in high-dimensional geometry; see, e.g., \cite{BORu, I-thesis,I00,goel2001reductions,I03b,pagh2017approximate} (online algorithms) and \cite{acw16,acw20} (offline algorithms based on FMM). They have numerous intrinsic and extrinsic motivations. Diameter is a standard extent measure and hence a classic high-dimensional problem for study; see, e.g., results in the streaming model \cite{I03b,agarwal2015streaming,halldorsson_et_al:LIPIcs.ESA.2025.58,khanna2025polynomial}. The \FNS problem is a natural primitive for many other algorithms (e.g., coreset constructions~\cite{BCl}), or generally for selecting diverse solutions (e.g., in the context of recommendation systems \cite{said2013user}).

Existing $c$-\FNS algorithms exhibit an intriguing sharp transition. At approximation factor $c=2$, the Diameter problem is trivial\footnote{For an arbitrary point $p\in P$, return the furthest point to it. This works in any metric.}, and \FNS admits a very efficient algorithm: in fact, it is enough to store only $O(d)\ll n$ points \cite{goel2001reductions}. However, for $c\in(1,2)$, the best algorithm is obtained by reducing to $c$-approximate Nearest Neighbor Search (\NNS) \cite{I-thesis}, resulting in $n^{\rho+o(1)}$ query time and $n^{1+\rho+o(1)}$ space for $\rho=\tfrac{1}{2c-1}$ (using~\cite{AR-optimal}).
Note that even for a slightly-below-2 approximation where $c=2-\delta$ for small $\delta>0$, the \FNS query time remains at least $n^{0.33}$, or, alternatively, the diameter problem has runtime $\ge n^{1.33}$.

So far it has remained unknown whether the Furthest Neighbor Search/Diameter problems admit more efficient approximation algorithms than Nearest Neighbor Search/Closest Pair for $c<2$.
   
\paragraph{Other Previous Approaches.} Both the approximate \OV and \FNS problems can be reduced to the Gap Set Similarity (\GSS) problem~\cite{ak20}: preprocess a dataset $P\subseteq\zo^d$ of points $p$ with $\|p\|_1=w_pd$, so that given a query $q$ with $\|q\|_1=w_qd$ such that there exists $p^*$ with $q\cdot p^*\ge w_1d$, we return a point $p\in P$ with $q\cdot p\ge w_2d$, where $w_p, w_q,w_1,w_2\in[0,1]$ are fixed parameters. This problem generalizes all  classic ``similarity search'' settings for boolean data considered in the literature, capturing algorithms such as MinHash \cite{Bro,BGMZ}, SimHash~\cite{Char}, Chosen Path \cite{christiani2017set} and Approximate Nearest Neighbor Search  \cite{andoni18-icm}.
    
The $c$-\OV problem is equivalent to the \GSS problem by taking the complement of $q$, for parameters $w_p=\|p\|_1/d,w_q=1-\|q\|_1/d,w_1=\min\{w_p,w_q\},w_2=w_1/c$. For this regime, \cite{ak20} obtains a query time that is still $n^{\Omega(1)}$ even for approximation $c=2$. 

Interestingly, \cite{ak20} show that their algorithm is {\em tight} for some settings of $w$'s (in the List-of-Points model, a specific model of computation that captures most data-independent data structures for high-dimensional problems). %
Their algorithm is {\em data-independent} in that it is based on random hash functions/space partitions, which are chosen obliviously to the dataset $P$. This is in constrast to the {\em data-dependent} algorithms, where such a space partition may be chosen as a function of the entire dataset $P$. Data-dependent algorithms have indeed led to improved algorithms for nearest neighbor search; see survey~\cite{andoni18-icm} and discussion in Section~\ref{sec:related}. \cite{ak20} leave it as an open question to develop more efficient, data-dependent algorithms for \GSS.\aanote{}
\aanote{} \aanote{}
\Shunhua{}\aanote{}
\Shunhua{}

\subsection{Our Results}

The above connections highlight a particular gap in our understanding of $c$-\OV and $c$-\FNS: for approximation $c=2-\delta$, the best algorithms obtain runtime of at least $n^{1+\Omega(1)}$ for offline problems, and
query time (or space blow-up) of $n^{\Omega(1)}$ for online problems.

In this paper we address this gap by developing new algorithms for $c$-\OV and $c$-\FNS problems. In particular, for approximation $c=2-\delta$ we obtain the following algorithms.

\begin{theorem}[Main \OV algorithm; see Section~\ref{sec:ovAlgorithm}]
\label{thm:ovAlgorithmIntro}
For any $\delta>0$, we can solve $(2-\delta)$-approximate online \OV with $n^{O(\delta)+o(1)}d$ query time and $O(n^{1+o(1)}d^{O(1)}+nd)$ space. Similarly, we can solve offline approximate \OV in time $n^{1+O(\delta)+o(1)}d^{O(1)}$.
\end{theorem}

\begin{theorem}[Main \FNS/Diameter algorithm; see Section~\ref{sec:fnsAlgorithm}]
\label{thm:fnsAlgorithmIntro}
For any $\delta>0$, we can solve $(2-\delta)$-approximate online \FNS in the Hamming space with $n^{O(\sqrt{\delta})+o(1)}d$ query time and $O(n^{1+o(1)}d^{O(1)}+nd)$ space. Similarly, we can approximate the diameter of a pointset in time $n^{1+O(\sqrt{\delta})+o(1)}d^{O(1)}$.
\end{theorem}

This represents the first direct improvement for the $c$-\FNS problem in the Hamming space for $c<2$ approximation  since \cite{goel2001reductions}. In fact, our results imply that approximate \FNS has  a polynomially better algorithm than the approximate Nearest Neighbor Search problem even for $c=2-\delta$. There are lower bounds on the latter showing that query time or space blow-up needs to be $n^{\Omega(1)}$ in common models of computation in the area, such as (data-dependent) LSH \cite{ar16lower} or List-of-Points/LSF models~\cite{christiani16-lower,alrw17-tradeoffs,ak20}.

As expected from the above connection to \GSS, our algorithms are intrinsically data-dependent. As in some previous work on data-dependent algorithms \cite{AR-optimal,alrw17-tradeoffs,gajulapalli2026online}, the approach is in two steps. In the first step, we develop algorithms for specialized pseudo-random instances of the problems (which are, somewhat surprisingly, different from the random instances of~\cite{ak20}). In the second step, we show how to reduce any worst-case instance to such a pseudo-random instance. This step leverages a ``heterogeneous regularity lemma'', which may be of independent interest. This lemma is inspired by Szemer\'{e}di regularity lemma for graphs \cite{szemeredi1975regular}, and, to the best of our knowledge, this is the first instance of such regularity used in the context of high-dimensional geometric algorithms.
We leave the details to the Technical Overview in Section~\ref{sec:tech}.

Finally we remark that, for the online problems, one can trade-off the query time with space to obtain $n^{o(1)}d$ query time; this is similar to (and in fact leverages) trade-offs from~\cite{ak20,alrw17-tradeoffs}.

\subsection{Further Related Work}
\label{sec:related}

\paragraph{Data-Dependent Algorithms.} Our algorithms fall in the line of research on data-dependent algorithms. Such algorithms, in the context of high-dimensional algorithms, have become prominent especially with the improved algorithms for \NNS and Closest Pair \cite{AINR-subLSH,AR-optimal} (though a number of earlier algorithms were also implicitly data-dependent, e.g., \cite{Ind98b} for \NNS under $\ell_\infty$ and even \cite{goel2001reductions} for Diameter/\FNS). Other recent data-dependent algorithms include \cite{arsn17-lsfForest,annrw18-spectralGaps,annrw18-holder,kush2021near,anrw21-beyondPartitions,jayaram2024data,bao2025averagedistortionsketching,ajw25-ccFramework}; see also survey~\cite{andoni18-icm}. 

The aforementioned data-dependent algorithms use one of the two conceptual approaches. In the first approach, the idea is to design an ``average-case'' algorithm that works for any fixed but arbitrary distribution of the input points (e.g., uniform over the dataset $P$), which can then be transformed into a worst-case algorithm via Multiplicative-Weights Update. In the second approach, the idea is to reduce a worst-case dataset to a pseudo-random instance, often referred to as a ``random instance'' (e.g., see discussion in \cite{ak20}) as it corresponds to a dataset that looks like it was chosen from the most natural uniform distribution. 

Our approach is conceptually closer to the second approach, but differs in a crucial aspect. Here, we identify a class of ``pseudo-random instances'' drawn from a non-uniform (heterogeneous) distribution instead of the standard uniform distribution. Using a heterogeneous regularity lemma that we introduce, we can reduce any arbitrary dataset to such pseudo-random instances. An extra bonus of our algorithm is also that there's no data-dependent recursion --- unlike all aforementioned data-dependent algorithms --- thus removing one typical source of complexity of such algorithms.

\paragraph{Related Problems.} The Diameter and \FNS problems have been extensively studied in low-dimensional Euclidean space as early as \cite{Sham}; see also \cite{bkos-cge-97}. The approximate versions (when $d$ is small) were also studied in \cite{AMSur,b-eatdd-98}. We also note that most of these approximate algorithms for %
Diameter/\FNS are for the Euclidean space, where the sharp approximation threshold happens at $c=\sqrt{2}$ (instead of $c=2$ for the Hamming space).

The Hopcroft problem is essentially the \OV problem over a general field, originally stated as a question about incidences between a set of $n$ points and a set of $n$ hyperplanes (lines in 2D). While originally studied in low-dimensional spaces, recent research has also focused on high-dimensional versions (the version that captures \OV); see, e.g., \cite{williams2014finding}. One can view results on approximate \OV as results on an {\em approximate} version of the Hopcroft problem. 

Finally, another related problem is of Maximum/Minimum Inner Product (\MaxIP/\MinIP), where the goal is to preprocess a set of points $P$ so that, for a given query $q$, we can efficiently find $p\in P$ that maximizes or minimizes $p\cdot q$. One can immediately see that \OV is a special case of this problem. Approximate versions of \MaxIP/\MinIP have been studied, e.g., in~\cite{chen2019equivalence,abboud2025finer}, though for dimension $d=\omega(\log n)$, it is SETH-hard to approximate better than a factor of $2^{(\log n)^{1-o(1)}}$ \cite{abboud2017distributed,chen2020hardness}. Our notion of approximation for \OV/\FNS is slightly different, which allows for more efficient algorithms.

\aanote{}

\subsection{Open Problems}
It remains open to design data-dependent algorithms for $c$-\OV and $c$-\FNS with optimal exponents. While optimal data-independent algorithms for these problems were partially resolved in \cite{ak20}, our paper represents a first step towards achieving optimal data-dependent algorithms when $c = 2-\delta$ with small $\delta$. %
It is also an interesting open problem to prove lower bounds for data-dependent approximate $\OV$ and $\FNS$ algorithms.

Another immediate open problem arising from our paper is whether the dependence of $2^{2^{\poly(1/\delta)}}$ in our regularity lemma can be improved (or a different type of regularity lemma, with smaller dependence, would suffice for our algorithm).

Yet another question is whether our results on Diameter/\FNS can be extended to the Euclidean space: in particular whether, for approximation $c=\sqrt{2}-\delta$, one can get similar $n^{O(\delta)}$ factors (instead of the currently-best $n^{\Omega(1)}$).

\subsection{Organization}

In Section~\ref{sec:tech}, we give a technical overview of our algorithms. In Section~\ref{sec:hrl}, we introduce and prove the Heterogeneous Regularity Lemma. In Section~\ref{sec:ovAlgorithm}, we present our \OV algorithms, proving Theorem~\ref{thm:ovAlgorithmIntro}.
In Section~\ref{sec:fnsAlgorithm}, we present our \FNS algorithms, proving Theorem~\ref{thm:fnsAlgorithmIntro}.

%% file: tech.tex
\section{Technical Overview}\label{sec:tech}

In this section we provide an overview of our algorithms for $(2-\delta)$-\OV and $(2-\delta)$-\FNS. We focus on the online version, noting that the standard reduction immediately yields an offline algorithm as well.

At a high level, our algorithm first decomposes the dataset and its coordinates into structured sub-datasets that are ``approximately regular'' (see definition in Section~\ref{sec:tech_regularity}). For each sub-dataset, we then apply one of three simple algorithms. The decomposition step is intrinsically {\em data-dependent}, but all three simple algorithms are completely {\em data-independent}.

We introduce the main algorithmic ideas by considering progressively more general problems.
As a warm-up, we consider $2$-\OV on datasets that are {\em perfectly regular} and show that it can be efficiently solved with one of two simple data-independent algorithms (Section~\ref{sec:tech_warm_up}). We then generalize this approach to the $(2-\delta)$-\OV problem by introducing the third data-independent algorithm based on approximate near neighbor search (Section~\ref{sec:tech_ov_perfect}). Next, we show how to reduce an arbitrary dataset to the case of a regular dataset via a {\em heterogeneous regularity lemma}, which decomposes the dataset and its coordinates into approximately regular sub-datasets. Our regularity lemma can be viewed as a weaker version of the Szemer\'{e}di regularity lemma  and may be of independent interest (Section~\ref{sec:tech_regularity}). Finally we present a streamlined description of our full $(2-\delta)$-\OV and $(2-\delta)$-\FNS algorithms in Sections~\ref{sec:tech_ov} and \ref{sec:tech_fns}.

\paragraph{Notation.}
We denote $[n] := \{1,2,\cdots,n\}$, and let $2^{[n]}$ be its power set, i.e., the set of all subsets of $[n]$. We use $\sqcup$ to denote disjoint union.

For any vector $p \in \{0,1\}^d$, we interchangeably view $p$ as a boolean string of length $d$ and as a subset of $[d]$. We say $p \in \{0,1\}^d$ has weight $k$ if the number of $1$'s in $p$ is $k$, and we define its density as $\frac{k}{d}$. We also denote the complement of $p$ as $\ov{p} := [d] \backslash p$. 

Given an $n$-point dataset $P \subseteq \{0,1\}^d$, we also view it as a matrix $P \in \{0,1\}^{n \times d}$, and we use $P_{i,j}$ to denote the $j$-th entry of its $i$-th data point. For subsets $A \subseteq [n]$ and $B \subseteq [d]$, we use $P_{A,B}$ to denote the sub-matrix of $P$ with rows in $A$ and columns in $B$, and we also refer to $P_{A,B}$ interchangeably as a sub-dataset of $P$.

\subsection{$2$-\OV on Perfectly Regular Datasets}\label{sec:tech_warm_up}
To build intuition, we first consider a ``random instance'', where each point in the dataset $p\in P$ has each coordinate set to one with some fixed probability $\sigma\in(0,1)$. Below, we will not need the full randomness, and instead distill the required pseudo-random property into the following:

\begin{definition}[Perfectly regular dataset]
\label{def:perfectRegularity}
A dataset $P \subset \{0,1\}^d$ is called \emph{perfectly regular} if every data point $p \in P$ contains the same number of ones, and every column of $P$ contains the same number of ones.
\end{definition}

Intuitively, perfect regularity captures the structure of the aforementioned random instance (ignoring the tiny density deviations of a random instance). Note that the required property is only a constraint on the dataset, not the query (which we consider worst-case).

On perfectly regular datasets,
it turns out the $2$-\OV problem admits a simple solution. In particular, we argue below that, for any given query point $q$:  either (1) there is no orthogonal point $p\in P$, or (2) there are so many approximate solutions that we can find one by sampling. 

The argument is as follows. Suppose each data point has weight $w_p d$ (i.e., $\sigma=w_p$) and the query has weight $w_q d$. Let us also define $\tau=w_q$ (later $\tau$ will take a slightly different role). Defining
\[
w = \frac{w_p + w_q}{2},
\]
our goal is to output a $2$-approximate solution $p \in P$ such that $|p \cap q| \leq \frac{wd}{2}$ whenever there exists $p^* \in P$ with $p^* \cap q = \varnothing$. We argue that one of the following two cases must hold:

\paragraph{Case 1 (no solutions).} If $\sigma + \tau > 1$, then every data point $p \in P$ must intersect the query $q$ on at least one coordinate. In this case, the algorithm simply outputs ``no''.

\paragraph{Case 2 (many approximate solutions).} If $\sigma + \tau \leq 1$, we claim that the expected intersection size of $p$ and $q$ is at most $\frac{w d}{2}$.
Indeed, using the (perfect) regularity of the dataset, we have
\[
\mathbb{E}_{p \in P}[|p \cap q|] = \sum_{\ell: q_\ell = 1} \Pr_{p \in P}[p_\ell = 1] = \sum_{\ell: q_\ell = 1} \sigma = \sigma \tau d,
\]
and, applying AM-GM and using the assumption $\sigma + \tau \leq 1$, we further obtain:
\[
\mathbb{E}_{p \in P}[|p \cap q|]=\sigma \tau d \leq \frac{1}{4} (\sigma + \tau)^2 d \leq \frac{(\sigma+\tau)d}{4} = \frac{w d}{2}.
\]
Applying Markov's inequality, we conclude that a random point $p\in P$ has intersection size $|p\cap q|\le wd/2$ with probability at least $\Omega(1/d)$.

Overall, at preprocessing, we can sample and keep only $O(d^2)$ random points from the dataset (enough by standard amplification, union bound over all possible queries). Note that this recovers the simplicity of the 2-\FNS algorithm from~\cite{goel2001reductions}.

\subsection{$(2-\delta)$-\OV on Perfectly Regular Datasets}\label{sec:tech_ov_perfect}
\label{sec:ovRegularTO}
We now show how to extend the previous approach to the $(2-\delta)$-\OV problem. Recall that our goal is to output a $(2-\delta)$-approximate solution $p \in P$ such that $|p \cap q| \leq (1 - \frac{1}{ 2 - \delta})wd$ whenever there exists $p^* \in P$ with $p^* \cap q = \emptyset$. Since $\frac{1}{2} - \delta \leq 1 - \frac{1}{ 2 - \delta}$, in the rest of the paper we will consider the stronger condition $|p \cap q| \leq (\frac{1}{2} - \delta) wd$.

Compared to $2$-\OV, the previous dichotomy for perfectly regular datasets now becomes a trichotomy. This is because the sufficient condition for having many approximate solutions (case 2) becomes stricter: we now require the expected intersection size to be at most $(\frac{1}{2} - \Theta(\delta)) w d$, which holds under the stronger condition that $\sigma + \tau \leq 1 - \Theta(\delta)$. Consequently, now we need to consider a third boundary case, when $1 - \Theta(\delta) \leq \sigma + \tau \leq 1$. To recap the three cases:

\paragraph{Case 1 (no solutions).} If $\sigma + \tau > 1$, then same as before the algorithm simply outputs ``no''.

\paragraph{Case 2 (many approximate solutions).} If $\sigma + \tau \leq 1 - 4 \delta$, AM-GM inequality again gives that
\begin{align*}
\sigma \tau d \leq \frac{1}{4} (\sigma + \tau)^2 d \leq \left(\frac{1}{4} - \delta\right) (\sigma+\tau) d = \left(\frac{1}{2} - 2 \delta\right) w d.
\end{align*}
Again, by Markov's inequality,  a random $p \in P$ is a $(2-\delta)$-approximate \OV solution with $\Omega(\delta)$ probability. As before, sampling $O(d^2)$ points from the dataset is enough (we can assume $\delta>1/d$ wlog).

\paragraph{Case 3 (boundary case).} If $1 - 4 \delta < \sigma + \tau \leq 1$, then the combined density of any data point and the query is close to $1$. We make the following key observation for this case by considering the complement $\ov{q}$ of the query $q$: 
\begin{itemize}
\item $\|p^* - \ov{q}\|_1 \leq O(\delta d)$ for any $p^*$ orthogonal to $q$.
\item $\|p - \ov{q}\|_1 \geq \Omega(d)$ for any $p$ with $|p \cap q| \geq (\frac{1}{2} - \delta) wd$. 
\end{itemize}
This setting now exactly corresponds to the approximate near neighbor search problem under Hamming distance, defined as follows: 
\begin{definition}[Hamming $(c,r)$-\NNS]\label{def:ANN}
For any $c \geq 1$ and $r > 0$, the $(c,r)$-Approximate Near Neighbor Search problem (\NNS) is to construct a data structure over a set of points $P \subset \{0,1\}^d$ such that given any query $q \in \{0,1\}^d$, if there exists a point $p \in P$ with $\|p-q\|_1 \leq r$, then the data structure returns any $p' \in P$ such that $\|p'-q\|_1 \leq cr$. 
\end{definition}
In particular, the above is a reduction to the Hamming $(c,r)$-\NNS where $r = \Theta(\delta d)$ and approximation $c = 1/\Theta(\delta)$. We can solve this problem with $n^{O(\delta)}$ query time using the following algorithm from say\footnote{The best \NNS algorithms in this setting are data-dependent, but it would be enough to use a data-independent \NNS algorithm as well, up to a constant in the exponent.}  \cite{ak20,alrw17-tradeoffs}.
\begin{theorem}[Hamming \NNS \cite{alrw17-tradeoffs,ak20}]\label{thm:ANN}
Fix any approximation factor $c\ge 2$ and any exponents $\rho_q,\rho_p \geq 0$ such that $\rho_q + \rho_p \leq O(1/c)$. Given any dataset $P \subset \{0,1\}^d$ of size $n$, there exists a data structure that solves Hamming $(c,r)$-\NNS with high probability using $O(d\cdot n^{\rho_q+o(1)})$ query time, $O(n^{1+\rho_p+o(1)} + dn)$ space, and $O(d \cdot n^{1+\rho_p+o(1)})$ preprocessing time.
\end{theorem}

The overall algorithm just runs one of the three cases, based on the densities of the data points and the query, solving $(2-\delta)$-\OV with query time of
$
O(d^2 + n^{O(\delta)})$.

\subsection{Reduction to a Regular Case: Heterogeneous Regularity Lemma}\label{sec:tech_regularity}
The above approach solves $(2-\delta)$-\OV problem on perfectly regular datasets. In order to extend to general datasets, a natural approach is to reduce such a general dataset to a regular one. Indeed, such an approach was previously undertaken in~\cite{AR-optimal} for the \NNS problem. Alas, in our case, it is unclear if one can have a general reduction to the perfect regular case from Definition~\ref{def:perfectRegularity} (even with natural relaxations in parameters).

Instead, we introduce a weaker notion of regularity, which corresponds to a more involved randomized instance. Our notion of regularity --- heterogeneous regularity --- captures the following randomized instance where the columns are split into $k$ groups $B_1,\ldots B_k$, and for some parameters $\sigma_1,\ldots \sigma_k$, the coordinate $\ell\in B_j$ of any point $p\in P$ is independently set to 1 with probability $\sigma_j$.
In the next section we will show that the algorithm from Section~\ref{sec:tech_warm_up}  generalizes to this heterogeneous regularity.
\begin{definition}[Block $\varepsilon$-regularity, informal version of Definition~\ref{def:regularity}]
For any $\varepsilon < 1$ and any $n$ boolean vectors $P \subset \{0,1\}^m$, let $\sigma := \frac{\sum_{p \in P}|p|}{|P|m}$ denote the density of the ones in $P$. For any vector $p \in P$, let $\sigma^p$ denote the density of $p$, and for any column $\ell \in [m]$, let $\rho^\ell$ denote the density of the $\ell$-th column of $P$. We say $P$ is \emph{$\varepsilon$-regular} if
\begin{align*}
|\sigma^p - \sigma| \leq \varepsilon \text{ for all } p \in P,
~~\text{and } |\rho^\ell - \sigma| \leq &~ \varepsilon ~ \text{for all } \ell \in [m].
\end{align*}
\end{definition}
We prove the following regularity lemma. 
\begin{theorem}[Heterogeneous regularity lemma, informal version of Theorem~\ref{thm:regularity}]
\label{thm:hrlTO}
Given any $n \times d$ boolean matrix $P$, there exists a partition of the rows $[n] = \sqcup_{i \in [K]} A_i$ and, for each $i \in [K]$, a partition of the columns $[d] = \sqcup_{j \in [k]} B_{i,j}$ such that every sub-matrix $P_{A_i, B_{i,j}}$ is $\varepsilon$-regular. Moreover, $K \leq 2^{2^{O(\varepsilon^{-4})}}$ and $k \leq 2^{2\varepsilon^{-4}}$ and the partition can be computed in  $O(nd K k^2)$ time.
\end{theorem}

We note that this statement is related to (and indeed inspired by) the Szemer\'{e}di regularity lemma \cite{szemeredi1975regular}. The latter states that any graph can be decomposed into approximately regular parts, which can be seen a decomposition of a boolean (square) matrix.
At first glance, the Szemer\'{e}di regularity lemma seems useful to prove Theorem~\ref{thm:hrlTO}, but there are two obstacles to doing so directly: 1) our matrix $P$ is non-square $n\times d$, 2) it is for dense graphs which is insufficient for us when the weight of the points $w_p\ll1$. Furthermore, Szemer\'{e}di produces a number of parts that is a ``galactic'' tower-exponential in $1/\eps$.

Our proof of Theorem~\ref{thm:hrlTO} addresses all of the above obstacles. In particular,
in the heterogeneous regularity lemma, rows and columns are treated differently (and hence the name ``heterogeneous''):the the column partition is allowed to depend on the row block. This weaker requirement reduces the number of sub-matrices to double exponential in $\varepsilon^{-1}$ (vs tower exponential in the Szemer\'{e}di regularity lemma).

The proof of the heterogeneous regularity lemma leverages the proof approach from Szemer\'{e}di regularity lemma. We consider a potential function $f$ that is roughly the sum of the square of the densities of all sub-matrices (see Def.~\ref{def:potential_function} for the formal definition). This potential function is always upper bounded by $nd$, and any refinement that further partitions a sub-matrix can only increase its value. 
The proof begins with the trivial partition $A_1 = [n]$ and $B_{1,1} = [d]$. We then iteratively find a sub-matrix $(A_i, B_{i,j})$ that is not yet $\varepsilon$-regular and perform: (1) a row refinement that partitions $A_i$ into $\varepsilon^{-k}$ subsets, followed by (2) a column refinement that partitions $B_{i,j}$ into two subsets. We show that after each iteration of row and column refinements, the potential function $f$ increases by at least $\varepsilon^4 n d$. This refinement process is repeated for at most $\varepsilon^{-4}$ iterations, so we have $k \leq 2^{\varepsilon^{-4}}$, and $K \leq \varepsilon^{-k} \leq 2^{2^{O(\varepsilon^{-4})}}$.

We remark that other versions of regularity lemmas have been studied, including in the context of theoretical computer science. Beyond Szemer\'{e}di's lemma, the most well-known are the ``weak regularity lemmas'' of Frieze-Kannan \cite{frieze1999quick}, as well as other variants~\cite{trevisan2009regularity,oveis2013new}. These weak regularity lemmas achieve a better dependence on $1/\eps$ (e.g., as small as polynomial). However, their guarantees are insufficient for our purposes.

\subsection{$(2-\delta)$-\OV Using Heterogeneous Regularity Lemma}\label{sec:tech_ov}
We are now ready to overview our $(2-\delta)$-\OV algorithm that uses the heterogeneous regularity lemma with $\varepsilon = O(\delta)$. Note that our regularity lemma does not reduce to the previously discussed ``perfectly regular'' setting from Section~\ref{sec:ovRegularTO}, where all coordinates were basically the same.

To address the heterogeneity of coordinates resulting from our regularly lemma, we develop a new ``three cases'' lemma, similarly to the three cases for perfectly regular datasets  from Section~\ref{sec:tech_ov_perfect}.

\begin{lemma}[Three-cases lemma for $(2-\delta)$-\OV, informal version of Lemma~\ref{lem:cases}]\label{lem:ov_cases_informal}
Let $P \subset \{0,1\}^d$ be a size-$n$ dataset with weight $w_p d$, and let $[d] = \sqcup_{j=1}^k B_j$ be a column partition such that each $P_{[n],B_j}$ is $\varepsilon$-regular with average density $\sigma_j$. For any query $q \in \{0,1\}^d$ with weight $w_p d$, let $\tau_j$ denote the density of $q$ on $B_j$, and let $w = \frac{w_p + w_q}{2}$. Then at least one of the following three cases holds: 
\begin{itemize}
\item \textbf{Case 1 (no solutions):} There exists $j \in  [k]$ such that $\tau_j+\sigma_j \geq 1+\varepsilon$.
\item  \textbf{Case 2 (many approximate solutions):} $\sum_{j \in [k]}\tau_j \sigma_j |B_j| \leq \left( \frac{1}{2}-\Theta(\delta) \right)  wd$.
\item \textbf{Case 3 (boundary case):} Let $S := \{j \in [k] ~|~ \tau_j + \sigma_j \in [1-\Theta(\delta),1+\varepsilon]\}$. Then $\sum_{j \notin S} \tau_j |B_j| \leq 0.1 wd$.
\end{itemize}
\end{lemma}
The main difference between Lemma~\ref{lem:ov_cases_informal} and the three cases in Section~\ref{sec:tech_ov_perfect} is in the boundary case. Here, we cannot guarantee that in every set $B_i$ the total density of a data point and the query is close to $1$. Instead, we establish a weaker condition that is still sufficient for the \NNS algorithm. Specifically, we define $S$ as the collection of $B_i$'s where $\tau_j + \sigma_j$ is close to $1$, and show that most of the ones of the query have to fall within $S$. This is because the intersection probability outside $S$ is smaller than inside $S$, and if the query had many ones outside $S$, then the expected intersection size of $p$ and $q$ would be smaller, reducing back to Case 2 where there are many approximate solutions. 

This weaker condition still ensures a large gap in the Hamming distance. Let $B_S$ denote the coordinates in $B_j$ for $j\in S$. Now we have 
\begin{itemize}
\item $\|p^*_{B_S} - \ov{q}_{B_S}\|_1 \leq O(\delta w d)$ for any $p^*$ orthogonal to $q$.
\item $\|p_{B_S} - \ov{q}_{B_S}\|_1 \geq \Omega(w d)$ if the intersection size $|p \cap q| \geq (\frac{1}{2} - \delta) wd$. 
\end{itemize}
Thus, we can still solve this boundary case using the $(c, r)$-\NNS data structure of Theorem~\ref{thm:ANN} with $c = 1/\Theta(\delta)$ and $r = \Theta(\delta w d)$.

\paragraph{Algorithm.} We now present a simplified description of our $(2-\delta)$-\OV algorithm. The full algorithm can be found in Section~\ref{sec:ovAlgorithm}.

When preprocessing with dataset $P$, we apply the heterogeneous regularity lemma to decompose the rows $[n] = \sqcup_{i \in [K]} A_i$ and, for each $i \in [K]$, the columns $[d] = \sqcup_{j \in [k]} B_{i,j}$, so that each $P_{A_i,B_{i,j}}$ is $\varepsilon$-regular, with average density denoted by $\sigma_{i,j}$. 
To prepare for the boundary case, we also build a $(c, r)$-\NNS data structure (Theorem~\ref{thm:ANN}) where $c = 1/\Theta(\delta)$ and $r = \Theta(\delta w d)$ for each $\ell \in [K]$ and every possible subset of column blocks in $2^{[k]}$. Each such \NNS data structure uses $n^{1+o(1)}$ space, so the total space is
$
n^{1+o(1)} \cdot 2^{2^{O(\delta^{-4})}}=n^{1+o(1)}$ since if $\delta$ is too small, we can choose a slightly larger $\delta>1/\log\log\log n$ instead.

When querying with $q$, let $\tau_{j}$ denote the density of $q$ on $B_j$. For each $i \in [K]$, we identify the corresponding case of Lemma~\ref{lem:ov_cases_informal} based on $\sigma_{i,j}$ and $\tau_j$:
\begin{itemize}
\item \textbf{Case 1 (no solutions):} The algorithm returns ``no''.
\item  \textbf{Case 2 (many approximate solutions):} The algorithm randomly samples $O(d \log n)$ data points to find a $(2-\delta)$-\OV solution.
\item \textbf{Case 3 (boundary case):} The algorithm first finds $S = \{j \in [k] ~|~ \tau_j + \sigma_{i,j} \in [1-\Theta(\delta),1+\varepsilon]\}$, and queries the \NNS data structure prepared for $S$, which takes $n^{O(\delta) + o(1)}$ time.
\end{itemize}
The total query time is $O(d \log n + n^{O(\delta) + o(1)})$.

\subsection{$(2-\delta)$-\FNS Using Heterogeneous Regularity Lemma}\label{sec:tech_fns}

Finally, we discuss our $(2-\delta)$-\FNS algorithm. Using the standard reduction, we can reduce the problem to its threshold version, which we refer to as  $(c,\alpha)$-\FNS: 
\begin{definition}[Approximate online $(c,\alpha)$-\FNS]
\label{def:cAlphaFNS}
Fix an approximation factor $c>1$ and a threshold $\alpha\in(0,1]$.
In the {\em $(c,\alpha)$-approximate online \FNS} problem, 
we need to preprocess a dataset $P$ of $n$ vectors in $\zo^d$, each of weight $w_pd$, so that given a query of weight $w_qd$ such that there exists $p^* \in P$ satisfying $\|p^* - q\|_1 \geq \alpha (w_p + w_q) d$
(equivalently $|p^* \cap q| \leq \frac{1-\alpha}{2} (w_p + w_q) d$), 
one can output a $(2-\delta)$-approximate \FNS solution $p \in P$ such that
\begin{align*}
\|p - q\|_1 \geq \alpha (w_p + w_q) d / c, \\ \text{ which is equivalent to }\\ |p \cap q| \leq \frac{1 -\alpha/c}{2} (w_p + w_q) d.
\end{align*}
\end{definition}

We can show that it's enough to consider $\alpha \geq 1/3$, since otherwise we can modify the dataset by flipping a well-chosen set of coordinates to reduce to $\alpha\ge 1/3$ (see Lemma~\ref{lem:alpha_lower_bound}). 

Note that $c$-\OV is a special case of $(c,\alpha)$-\FNS when $\alpha = 1$. Our algorithm for $(2-\delta)$-\FNS follows the same template as the $(2-\delta)$-\OV algorithm. The main technical ingredient is a more general three-cases lemma that characterizes $\varepsilon$-regular sub-datasets based on the densities of the data points and the query. 
Case 1 (no solutions) now corresponds to the setting where the total intersection across all column blocks $B_j$ is greater than the threshold $(1-\alpha) wd$, where we let $w = \frac{w_p + w_q}{2}$ as before. Case 2 (many approximate solutions) is similar as before. Finally, for Case 3 (boundary case) we need a stronger condition than in Lemma~\ref{lem:ov_cases_informal}. Previously, the boundary case only guaranteed that the intersection outside $S$ is at most $\sum_{j \notin S} \tau_j |B_j| \leq 0.1 wd$. Here, in order to still use the \NNS algorithm, we show a much tighter characterization: the intersection outside $S$ must be very close to $(1-\alpha) wd$, up to a small additive error that we will show can be bounded by $\sqrt{\delta} wd$. 
Under this stronger condition, we have
\begin{itemize}
\item $\|p^*_{B_S} - \ov{q}_{B_S}\|_1 \leq O(\sqrt{\delta} w d)$ for any $p^*$ with $|p^*\cap q| \leq (1-\alpha) wd$.
\item $\|p_{B_S} - \ov{q}_{B_S}\|_1 \geq \Omega(\alpha w d)$ if the intersection size $|p \cap q| \geq \left(1 - \frac{\alpha}{2-\delta}\right) w d$. 
\end{itemize}
Thus, we can handle the boundary case using the $(c, r)$-\NNS data structure of Theorem~\ref{thm:ANN}, with $c = 1/\Theta(\sqrt{\delta} \alpha^{-1})$ and $r = \Theta(\sqrt{\delta} w d)$. 
The new three-cases lemma is stated below:
\begin{lemma}[Three-cases lemma for $(2-\delta)$-\FNS, informal version of Lemma~\ref{lem:cases_general}]\label{lem:fns_cases_informal}
In the same setting as Lemma~\ref{lem:ov_cases_informal}, for any $\alpha \in [1/3, 1]$, at least one of the following three cases holds: 
\begin{itemize}
\item \textbf{Case 1 (no solutions):} $\sum_{j \in [k]} \max\{0, \tau_j+\sigma_j-1-\varepsilon\} > (1-\alpha) wd$.
\item  \textbf{Case 2 (many approximate solutions):} $\sum_{j \in [k]}\tau_j \sigma_j |B_j| \leq \left(1 - \frac{\alpha}{2-\Theta(\delta)}\right) w d$.
\item \textbf{Case 3 (boundary case):} Let $S := \{j \in [k] ~|~ \tau_j + \sigma_j \in [1-\Theta(\delta),1+\varepsilon]\}$, let $B_S := \cup_{j \in S} B_j$, and let $\ov{B}_S := [d] \backslash B_S$. Then for any $p \in P$, 
\[
\left(1 - \alpha - O(\sqrt{\delta}) \right) w d \leq \left|p_{\ov{B}_S} \cap q_{\ov{B}_S} \right| \leq \left(1 - \alpha + O(\sqrt{\delta}) \right) w d.
\]
\end{itemize}
\end{lemma}

The $(2-\delta)$-\FNS algorithm is the same as the $(2-\delta)$-\OV algorithm, except now we use Lemma~\ref{lem:fns_cases_informal}. 
Overall, since $c=\Omega(1/\sqrt{\delta})$, we obtain
$n^{1+o(1)}$
space and
$O(d \log n + n^{O(\sqrt{\delta}) + o(1)})$ query time.

%% file: regularity-lemma.tex
\section{Heterogeneous Regularity Lemma}
\label{sec:hrl}

In this section, we introduce and prove the Heterogeneous Regularity Lemma that is used in later sections for \OV and \FNS algorithms. We start by introducing the following definitions.

\begin{definition}[$(K,k)$-partition]
    A \textbf{$(K,k)$-partition} of an $n$-point dataset $P$ over $\{0,1\}^{d}$ is a collection of sets $A_1,\dots, A_K$ partitioning $[n]$ and sets $B_{i,1}, \dots, B_{i,k}$ partitioning $[d]$ for each $i \in [K]$.
\end{definition} 
\begin{definition}[Density]
    Given an $n$-point dataset $P$ over $\{0,1\}^{d}$ and sets $A \subseteq [n]$ and $B \subseteq [d]$, we define the \textbf{density} of the block $(A,B)$ as
    \[
        d(A,B) = \frac{1}{|A||B|} \sum_{p \in A, \ell \in B} P_{p,\ell}.
    \]
\end{definition}
\begin{definition}[Block Regularity]\label{def:regularity}
    A block $(A,B)$ is called \textbf{$\varepsilon$-column-regular} with density $\sigma$ if for all $\ell \in B$, $d(A,\{\ell\}) \in (\sigma - \varepsilon, \sigma + \varepsilon)$. Similarly, a block $(A,B)$ is called \textbf{$\varepsilon$-row-regular} with density $\sigma$ if for all $p \in A$, $d(\{p\},B) \in (\sigma - \varepsilon, \sigma + \varepsilon)$. 
\end{definition}

We are now ready for the main statement.

\begin{theorem}[Heterogeneous regularity lemma]\label{thm:regularity}
Let $P \subseteq \{0,1\}^{d}$ be an $n$-point dataset where each point has weight $w_p d$, and let $\varepsilon > 0$. Then there exists a $(K,k)$-partition $\mathcal{P} = \{(A_i,B_{i,j})\}_{i\in[K],j \in [k]}$ of $P$, a subset $H \subseteq[K]$ with $\sum_{i \in H}|A_i| < \varepsilon n$, and subsets $G_i \subseteq [d]$ for each $i \in [K] \backslash H$ with $|G_i| \leq w_p \epsilon d$, such that each $(A_i, B_{i,j})$ satisfies the following two regularity guarantees:
    \begin{itemize}
        \item $(A_i, B_{i,j}\setminus G_i)$ is $\varepsilon$-column-regular with density $d(A_i, B_{i,j})$,
        \item $(A_i, B_{i,j})$ is $\varepsilon$-row-regular with density $d(A_i, B_{i,j})$.
    \end{itemize}
    Moreover, $K \leq \left(\frac{1}{\varepsilon}\right)^{2\varepsilon^{-4} \cdot 2^{2\varepsilon^{-4}}}$ and $k \leq 2^{2\varepsilon^{-4}}$, and $\mathcal{P}, \sigma_{i,j}$ are computable in $O(nd K k^2)$ time.
\end{theorem}

By repeatedly applying Theorem~\ref{thm:regularity} to the remaining rows in $H$ for $O(\log_{1/\epsilon} n)$ times, we can achieve the same guarantees with $H=\varnothing$ and $K \leq \log_{1/\eps} n\cdot \left(\frac{1}{\varepsilon}\right)^{2\varepsilon^{-4} \cdot 2^{2\varepsilon^{-4}}}$. This is summarized in the following corollary.
\begin{corollary}\label{cor:regularity}
In the setting of Theorem~\ref{thm:regularity}, there exists a $(K,k)$-partition $\mathcal{P} = \{(A_i,B_{i,j})\}_{i\in[K],j \in [k]}$ of $P$, and subsets $G_i \subseteq [d]$ for each $i \in [K]$ with $|G_i| \leq w_p \epsilon d$, such that each $(A_i, B_{i,j})$ satisfies the same two regularity guarantees as in Theorem~\ref{thm:regularity}. 
Moreover, $K \leq \log_{1/\epsilon} n \left(\frac{1}{\varepsilon}\right)^{2\varepsilon^{-4} \cdot 2^{2\varepsilon^{-4}}}$ and $k \leq 2^{2\varepsilon^{-4}}$, and $\mathcal{P}, \sigma_{i,j}$ are computable in $O(nd K k^2)$ time.
\end{corollary}

The proof of the heterogeneous regularity lemma is similar in structure to the proof of Szemer\'{e}di's regularity lemma. We start by defining the following potential function.

\begin{definition}[Potential function]\label{def:potential_function}
    Given an $n$-point dataset $P$ over $\{0,1\}^{d}$ and a $(K,k)$-partition $\mathcal{P} = \{(A_i,B_{i,j})\}_{i \in [K], j \in [k]}$, we define the potential function
    \[f(\mathcal{P}) := \sum_{i \in [K], j \in [k]} |A_i||B_{i,j}| \cdot d(A_i,B_{i,j})^2.\]
\end{definition}

\begin{definition}[Refinement of a partition]
 Given an $n$-point dataset $P$ over $\{0,1\}^{d}$ and a $(K,k)$-partition $\mathcal{P} = \{(A_i,B_{i,j})\}_{i \in [K], j \in [k]}$, we say another $(K',k')$-partition $\mathcal{P}' = \{(A_{i'},B_{i',j'})\}_{i' \in [K'], j' \in [k']}$ is a refinement of $\mathcal{P}$ if for any $(A_{i'},B_{i',j'}) \in \mathcal{P}'$, there exists $(A_i, B_{i,j}) \in \mathcal{P}$ such that $A_{i'} \subseteq A_i$ and $B_{i', j'} \subseteq B_{i,j}$.
\end{definition}

We now show some properties of the potential function. 

\begin{lemma} \label{lem:bounds-on-f}
    Given an $n$-point dataset $P$ over $\{0,1\}^{d}$ where each point has weight $w_p d$, for any $(K,k)$-partition $\mathcal{P}$ of $P$, we have $f(\mathcal{P}) \in [0,w_pnd]$.
\end{lemma}
\begin{proof}
    Denote the partition by $\mathcal{P} = \{(A_i,B_{i,j})\}_{i \in [K], j \in [k]}$. The potential function is positive since all terms are positive. Also, $d(A_i,B_{i,j})^2 \leq d(A_i,B_{i,j})$, so $f(\mathcal{P}) \leq \sum_{i,j}|A_i||B_{i,j}|d(A_i,B_{i,j}) = w_pnd$.
\end{proof}

\begin{lemma}\label{lem:monotonicity-of-f}
    For any $(K,k)$-partition $\mathcal{P}$ and any refinement $\mathcal{P}'$ of $\mathcal{P}$ we have $f(\mathcal{P}') \geq f(\mathcal{P})$.
\end{lemma}
\begin{proof}
 It suffices to show that if we refine a single block $(A,B)$ of $\mathcal{P}$ into two blocks $(A_1,B_1)$ and $(A_2,B_2)$, then the potential function does not decrease. We can assume without loss of generality that $A_1 = A_2 = A$, because the other case $B_1 = B_2 = B$ follows by an analogous proof. We have
 \[d(A,B) = \frac{|B_1|}{|B|} d(A,B_1) + \frac{|B_2|}{|B|} d(A,B_2).\]
 So,
 \begin{align*}
     |A||B| \cdot d(A,B)^2 &= |A||B| \left(\frac{|B_1|}{|B|} d(A,B_1) + \frac{|B_2|}{|B|} d(A,B_2)\right)^2 \\
    &= |A| \cdot \left(|B_1| \cdot d(A,B_1) + |B_2| \cdot d(A,B_2)\right)^2 / |B| \\
    &\leq |A| \cdot \left(|B_1| \cdot d(A,B_1)^2 + |B_2| \cdot d(A,B_2)^2\right)  \\
    &= |A||B_1| \cdot d(A,B_1)^2 + |A||B_2| \cdot d(A,B_2)^2. \end{align*}
By repeatedly applying the two block argument, we can conclude the statement holds for arbitrary refinements.
\end{proof}

\begin{lemma}\label{lem:column-refinement}
    For any $(K,k)$-partition $\mathcal{P} = \{(A_i,B_{i,j})\}_{i \in [K], j \in [k]}$ and any block $(A_i,B_{i,j})$, let $G \subseteq B_{i,j}$ be the set of columns $\ell$ such that that $d(A_i,\{\ell\}) \not\in (d(A_i,B_{i,j}) - \varepsilon, d(A_i,B_{i,j}) + \varepsilon)$, then there exists a refinement $\mathcal{P}'$ of $\mathcal{P}$ that is a $(K, k+1)$-partition such that $f(\mathcal{P}') \geq f(\mathcal{P}) + \frac{\varepsilon^2}{2} |A_i||G|$.
\end{lemma}
\begin{proof}
     Split $G$ into the columns $\ell$ where $d(A_i,\{\ell\}) \le d(A_i,B_{i,j}) - \varepsilon$ and those where $d(A_i,\{\ell\}) \ge d(A_i,B_{i,j}) + \varepsilon$, and define $G'$ to be the larger of these two parts. Define $r:=|G'|/|B_{i,j}|$. We define the refinement $\mathcal{P}'$ by replacing the block $(A_i,B_{i,j})$ with the two blocks $(A_i,G')$ and $(A_i,B_{i,j} \setminus G')$. We have
        \begin{align*}
            &~ |A_i||G'| \cdot d(A_i,G')^2 + |A_i||B_{i,j} \setminus G'| \cdot d(A_i,B_{i,j} \setminus G')^2\\
            =&~ |A_i||B_{i,j}| \left( r d(A_i,G')^2 +  \frac{\left(d(A_i, B_{i,j})- rd(A_i, G')\right)^{2}}{1-r}  \right) \\
            =&~ |A_i||B_{i,j}| \left( d(A_i,B_{i,j})^2 + \frac{r}{1-r} \left(d(A_i,G') - d(A_i,B_{i,j})\right)^2 \right) \\
            \geq&~ |A_i||B_{i,j}| \left( d(A_i, B_{i,j})^2 + \frac{r}{1-r} \varepsilon^2 \right) \\
            \geq&~ |A_i||B_{i,j}| \cdot d(A_i,B_{i,j})^2 + \frac{\varepsilon^2}{2}|A_i||G|.
        \end{align*}
        The first equality follows from the fact that $d(A_i,B_{i,j}) = r d(A_i,G') + (1-r) d(A_i,B_{i,j} \setminus G')$. The second equality is just algebraic manipulation. The third inequality is from the definition of $G'$ so that $|d(A_i,G') - d(A_i,B_{i,j})| \geq \epsilon$. The fourth inequality follows from $|G'| \geq |G| / 2$.
\end{proof}

Now we are ready to prove the heterogeneous regularity lemma.
\begin{proof}[Proof of Theorem \ref{thm:regularity}]
    We start with the trivial $(1,1)$-partition $\mathcal{P}_0 = \{([n],[d])\}$. We iteratively refine the partition in one of two ways: 
    \begin{itemize}
        \item \textbf{Row refinement:} For each block $(A_i,B_{i,j})$, we split $A_i$ into $\frac{1}{\varepsilon}$ sets $A_{i}^{j,1},\dots, A_{i}^{j,\frac{1}{\varepsilon}}$, where set $A_{i}^{j,t}$ contains all rows $p \in A_i$ such that $d(\{p\},B_{i,j}) \in [(t-1)\varepsilon, t\varepsilon)$. Then, we replace the set $A_i$ with the $\left( \frac{1}{\varepsilon} \right)^{k}$ sets $A_{i}^{j_1,t_1} \cap \dots \cap A_{i}^{j_{k},t_{k}}$ for sequences of $t_1,\dots,t_{k} \in [1/\varepsilon]$. 
        \item \textbf{Column refinement:} We split all blocks into two according to Lemma \ref{lem:column-refinement}.
\end{itemize}
    We always define $\sigma_{i,j}:=d(A_i,B_{i,j})$ and define $G_i:=\bigcup_{j \in [k]} \{\ell \in B_{i,j}: d(A_i,\{\ell\}) \not\in (\sigma_{i,j} - \varepsilon, \sigma_{i,j} + \varepsilon)\}$. Define $H := \{i \in [K]: |G_i| \ge w_p\varepsilon d\}$. If there are any blocks that are not $\varepsilon$-row-regular, we perform a row refinement. Otherwise, if $\sum_{i \in H} |A_i| \ge\varepsilon n$, we perform a column refinement. 
    After each column refinement, by Lemma \ref{lem:column-refinement} the potential function increases by at least $\frac{\varepsilon^2}{2}  (\varepsilon n) (w_p \varepsilon d) = \frac{\varepsilon^4}{2} w_p nd$. Since the potential function is at most $w_pnd$ by Lemma~\ref{lem:bounds-on-f}, and row refinements can't decrease it by Lemma \ref{lem:monotonicity-of-f}, we can perform at most $\frac{2}{\varepsilon^4}$ column refinements before $\sum_{i \in H} |A_i| \le\varepsilon n$. Each column refinement at most doubles $k$, so at the end of the process, we have $k \leq 2^{2\varepsilon^{-4}}$.

    Note that after each row refinement, all blocks are $\varepsilon$-row-regular, so we never perform two row refinements in a row. Each row refinement increases $K$ by a factor of at most $\left(\frac{1}{\varepsilon}\right)^{k}$, so at the end of the process, we have $K \leq \left(\frac{1}{\varepsilon}\right)^{2\varepsilon^{-4} \cdot 2^{2\varepsilon^{-4}}}$.

    Finally note that each row refinement and column refinement takes at most $O(kK nd)$ time, and there are at most $2\epsilon^{-4}$ row refinement and column refinement, so the time to construct the partition is at most $O(nd K k^2)$.
\end{proof}

%% file: OV-algorithm.tex
\section{$(2-\delta)$-\OV Algorithm}
\label{sec:ovAlgorithm}

In this section, we present our full algorithm for $(2-\delta)$-approximate \OV, thereby proving Theorem~\ref{thm:ovAlgorithmIntro}. Below we present the online version (i.e., data structure), noting that one obtain the offline version by the standard reduction. In particular, the main result of this seciton is the following:
\begin{theorem}\label{thm:ovAlgorithm} For any integers $n, d \geq 1$ and any $\delta\in(0,1)$,
there exists a data structure for the online $(2-\delta)$-approximate \OV problem using $O(n^{O(\delta)+o(1)}d)$ query time, $O(n^{1+o(1)}d^{O(1)}+nd)$ space, and $O(n^{1+o(1)}d^{O(1)})$ preprocessing time.
\end{theorem}

\subsection{\OV Algorithm Description}
We now present the algorithm solving $(2-\delta)$-approximate \OV. In this section we set the parameters as in Table~\ref{tab:parameters_OV}.
\begin{table}[!ht]
\renewcommand{\arraystretch}{1.2}
\centering
    \caption{Choice of parameters for the \OV algorithm.}
    \begin{tabular}{|c|c|c|c|}
    \hline
    {\bf Parameter} & $\varepsilon$ & $\varepsilon'$ & $c$ \\ \hline
    {\bf Value} & $0.01 \delta$ & $10 \delta$ & $\frac{1}{12 \varepsilon' + 12 \varepsilon}$  \\ \hline
    {\bf Parameter} & $r$ & $K$ & $k$ \\ \hline
    {\bf Value} & $2 (\varepsilon + \varepsilon')$ & $\log_{1/\varepsilon}n \cdot \left(\tfrac{1}{\varepsilon}\right)^{2\varepsilon^{-4} \cdot 2^{2\varepsilon^{-4}}}$ & $2^{2\varepsilon^{-4}}$ \\ \hline
    \end{tabular}
    \label{tab:parameters_OV}
\end{table}

We describe the preprocessing algorithm in Algorithm~\ref{alg:approx-ov-fns-prep}, which is used for both the \OV and \FNS algorithms. The \OV query algorithm is given in Algorithm~\ref{alg:approx-ov-query}.
\begin{algorithm}[H] \caption{$(2-\delta)$-\OV/\FNS Preprocessing} \label{alg:approx-ov-fns-prep} 
\begin{algorithmic}[1] 
\Statex \textbf{Input:} A set of $n$ points $P \subseteq \{0,1\}^{d}$ where each point has weight $w_p d$, parameter $\delta$.
\Statex \textbf{Output:} A $(K,k)$-partition $\mathcal{P}$, a collection of densities $\sigma_{i,j}$ and data structures $D_{i,S}$ for all $i \in [K]$, $j \in [k]$, $S \subseteq [k]$.
\vspace{1em} 
\Statex \begin{enumerate}[label=\arabic*., leftmargin=2em] 
\item Use the heterogeneous regularity lemma (Corollary~\ref{cor:regularity}) to find a $(K,
k)$-partition $\mathcal{P} = \{(A_i, B_{i,j})\}_{i \in [K], j \in [k]}$ of $P$ such that for all $i \in [K]$: 
    \begin{itemize}
        \item there exists a set $G_i \subseteq [d]$ of size at most $w_p\varepsilon d$ where $(A_i, B_{i,j}\setminus G_i)$ is $\varepsilon$-column-regular with density $d(A_i, B_{i,j})$ for each $j \in [k]$,
        \item $(A_i, B_{i,j})$ is $\varepsilon$-row-regular with density $d(A_i, B_{i,j})$ for each $j \in [k]$.
    \end{itemize}
\item For each $i \in [K]$ and each $S \subseteq [k]$, build a $(c, r)$-\NNS data structure $D_{i,S}$ from Theorem~\ref{thm:ANN} over the set of points $A_i$ restricted to the coordinates $\cup_{j \in S} B_{i,j}$. 
\item Return the $(K,k)$-partition $\mathcal{P}$, the densities $\sigma_{i,j} := d(A_i, B_{i,j})$, and the collection of $K \cdot 2^{k}$ data structures $D_{i,S}$. 
\end{enumerate} 
\end{algorithmic} 
\end{algorithm}

\begin{algorithm}[H] 
\caption{$(2-\delta)$-\OV Query} \label{alg:approx-ov-query} 
\begin{algorithmic}[1] 
\Statex \textbf{Stored:} A $(K,k)$-partition $\mathcal{P}$, a collection of densities $\sigma_{i,j}$ and data structures $D_{i,S}$ for all $i \in [K], j\in [k], S \subseteq [k]$.
\Statex \textbf{Input:} A query $q \in \{0,1\}^{d}$ of weight $w_q d$. 
\Statex \textbf{Output:} A $p \in P$ that is a solution to $(2-\delta)$-approximate \OV, or \textsc{Null} only if there is no point $p^* \in P$ orthogonal to $q$.
\vspace{1em} 
\begin{enumerate}[label=\arabic*., leftmargin=2em] \item For each $i \in [K]$, compute $\tau_{i,j} := \frac{1}{|B_{i,j}|} \sum_{\ell \in B_{i,j}} q_\ell$ for all $j \in [k]$, and then: 
\begin{enumerate}[i)] 
\item If there exists $j \in [k]$ such that $\tau_{i,j} + \sigma_{i,j} > 1 + \varepsilon$, continue to the next $i$.
\item Sample $O(\tfrac{\log n}{\varepsilon})$ random points from $A_i$. If any sampled point is a $(2-\delta)$-approximation, return it. 
\item Let $S := \{ j \in [k] \mid \tau_{i,j} + \sigma_{i,j} \in [1 - \varepsilon', 1 + \varepsilon'] \}$. Query $D_{i,S}$ with $\overline{q}$ restricted to the coordinates $\cup_{j \in S} B_{i,j}$. If the returned point is a $(2-\delta)$-approximation, return it. %
\end{enumerate} 
\item If no point has been returned yet, return \textsc{Null}. 
\end{enumerate} 
\end{algorithmic} 
\end{algorithm}

\subsection{Analysis}
We prove the algorithm is correct by analyzing each block $A_i$ of rows. The next lemma says that any pair of $P_{A_i}$ and $q$ must fall into one of three cases corresponding to steps 1(i), 1(ii), and 1(iii) in Algorithm \ref{alg:approx-ov-query}. The remaining three lemmas prove correctness in each of these cases.

In the following four lemmas, let $P$ be a set of points over $\{0,1\}^{d}$ with weight $w_pd$, and let $B_1, \dots, B_k$ be a partition of $[d]$. (When applying these lemmas, we take $P = P_{A_i}$ and $B_j = B_{i,j}$.) For each $j \in [k]$, define density $\sigma_j := d(P,B_j)$, and size $b_j := |B_j|$. Let $q$ be a query point with weight $w_qd$, and for each $j \in [k]$, let $\tau_j$ denote the density of $q$ on $B_j$. 
Assume that $(P,B_j)$ is $\varepsilon$-row-regular with density $\sigma_j$ for all $j \in [k]$ and there exists a set $G\subseteq [d]$ of size at most $w_p\varepsilon d$ such that $(P,B_j\setminus G)$ is  $\varepsilon$-column-regular with density $\sigma_j$. Also, recall that we defined $w=(w_p+w_q)/2$.

\begin{lemma}[Three cases]\label{lem:cases}
    Given any $\varepsilon, \varepsilon', \zeta, \zeta'$ such that $\epsilon \leq \epsilon'$ and $\frac{\varepsilon}{2}+\zeta'\leq \frac{1}{4}(\varepsilon + \varepsilon') \zeta$, at least one of the following three cases must hold: 
    \begin{itemize}
        \item \textbf{Case 1 (no solutions):} There exists an index $j \in  [k]$ such that 
            \[\tau_j+\sigma_j > 1+\varepsilon.\]
        \item  \textbf{Case 2 (many approximate solutions):} We have
            \[\sum_{j \in [k]}\tau_j\sigma_j b_j \leq \left( \frac{1}{2}-\zeta' \right)  wd.\]
        \item \textbf{Case 3 (boundary case):} Let $S := \{j \in [k] ~|~ \tau_j + \sigma_j \in [1-\varepsilon',1+\varepsilon']\}$. We have that
            \[\sum_{j \not\in S} (\tau_j+\sigma_j) b_j \leq \zeta wd.\]
    \end{itemize}
\end{lemma}
\begin{proof}
    We will assume that neither Case 1 nor Case 3 holds, and show that Case 2 must hold. First, note the following general inequality:
    \[\tau \sigma \leq \frac{1}{4}(\tau+\sigma)^{2}\]
    Since Case 1 does not hold, we have $\tau_j + \sigma_j \le 1+\varepsilon$ for all $j \in [k]$, and by the definition of $S$ and since $\epsilon \leq \epsilon'$, we have $\tau_j + \sigma_j \le 1-\varepsilon'$ for all $j \not \in S$. 
    So,  
   \begin{align*}
       \sum_{j=1}^{k} \tau_j \sigma_j b_j &\leq \frac{1}{4} \sum_{j=1}^{k} (\tau_j + \sigma_j)^2 b_j \\
    &= \frac{1}{4} \sum_{j \in S} (\tau_j + \sigma_j)^2 b_j + \frac{1}{4} \sum_{j \not\in S} (\tau_j + \sigma_j)^2 b_j \\
    &\leq \frac{1}{4} (1+\varepsilon) \sum_{j \in S} (\tau_j + \sigma_j) b_j + \frac{1}{4} (1-\varepsilon') \sum_{j \not\in S} (\tau_j + \sigma_j) b_j \\ 
    &= \frac{1}{4} (\varepsilon+ \varepsilon') \sum_{j \in S} (\tau_j + \sigma_j) b_j + \frac{1}{4} (1-\varepsilon') \sum_{j=1}^{k} (\tau_j + \sigma_j) b_j \\
    &= \frac{1}{4} (\varepsilon+ \varepsilon') \sum_{j \in S} (\tau_j + \sigma_j) b_j + \frac{1}{2} (1-\varepsilon') wd \\
    &\leq \frac{1}{4} (\varepsilon+ \varepsilon')(2-\zeta) wd + \frac{1}{2} (1-\varepsilon') wd \\
    & = \left(\frac{1}{2} - \frac{1}{4} \zeta (\varepsilon+ \varepsilon') + \frac{\varepsilon}{2} \right) wd \\
    &\leq \left(\frac{1}{2} - \zeta'\right) wd.
   \end{align*} 
   
So, Case 2 must hold.
\end{proof}

\begin{lemma}[Case 1 for \OV]\label{lem:case1ov}
    If there exists an index $j \in [k]$ such that $\tau_j + \sigma_j > 1+\varepsilon$, then there is no point $p \in P$ orthogonal to $q$.
\end{lemma}
\begin{proof}
    Since $B_j$ is $\varepsilon$-row-regular, for all $p \in P$, the density of $p$ in $B_j$ is greater than $\sigma_j - \varepsilon$. So, if $\tau_j + \sigma_j > 1+\varepsilon$, then for all $p \in P$, the density of $p$ in $B_j$ is greater than $1 -\tau_j$, so $p$ and $q$ must intersect in $B_j$.
\end{proof}

\begin{lemma}[Case 2 for \OV]\label{lem:case2ov}
    Let $\zeta' \ge  \delta+3\varepsilon$. If $\sum_{j \in [k]}\tau_j\sigma_j b_j \leq (\frac{1}{2}-\zeta') wd$, then sampling $O(\frac{\log n}{\varepsilon})$ random points from $P$ returns at least one point $p \in P$ such that $|p \cap q| \leq (\frac{1}{2}-\delta)wd$ with high probability. 
\end{lemma}
\begin{proof}
Let $p$ be a random point from $P$. We have
    \begin{align*}
        \mathbb{E}_{p \in P}[|p \cap q|] &= \frac{1}{|P|} \sum_{j \in [k]} \sum_{\ell \in  B_j \cap q} \sum_{p \in P} p_\ell\\
          &= \frac{1}{|P|} \sum_{j \in [k]} \sum_{\ell \in B_j \cap q \setminus G} \sum_{p \in P} p_\ell + \frac{1}{|P|} \sum_{\ell \in G \cap q} p_\ell \\
          &\leq \sum_{j \in [k]} \sum_{\ell \in B_j \cap q \setminus G} (\sigma_j + \varepsilon) + |G| \\
          &\leq \sum_{j \in [k]} \tau_j (\sigma_j+\varepsilon) b_j + |G| \\
          &\leq\left(\frac{1}{2}-\zeta'\right) wd + \varepsilon w_q d+ \varepsilon w_p d
          \\
         &= \left(\frac{1}{2} - \zeta'+2\varepsilon\right) wd.
    \end{align*}
    So, by Markov's inequality, we have $\Pr[|p \cap q| \geq (\frac{1}{2}-\delta)wd] \leq 1-\zeta'+\delta+2\varepsilon$. Since $\zeta' \geq \delta + 3 \epsilon$, if we sample $\frac{O(\log n)}{\zeta'-\delta-2\varepsilon} \leq O(\frac{\log n}{\epsilon})$ random points from $P$, with high probability at least one of them will satisfy $|p \cap q| < (\frac{1}{2}-\delta)wd$. 
\end{proof}
\begin{lemma}[Case 3 for \OV]\label{lem:case3ov}
    Let $c \leq \frac{1-2\delta-2\zeta}{6\varepsilon'+6\varepsilon}$ and $r=2(\varepsilon+\varepsilon')$. Let $S := \{j \in [k] ~|~ \tau_j + \sigma_j \in [1-\varepsilon',1+\varepsilon']\}$, and let $B_S := \cup_{i \in S} B_j$. If $\sum_{j \not\in S} (\tau_j+\sigma_j)b_j \leq \zeta wd$, then, with high probability, querying the $(c, r)$-\NNS data structure built on the coordinates $B_S$ with query $\ov{q}_{B_S}$ returns a point $p \in P$ such that $|p \cap q| \leq (\frac{1}{2}-\delta)wd$ if there exists a point $p^{*} \in P$ such that $p^{*} \perp q$.
\end{lemma}

\begin{proof}
    Let $\sigma_j^{p}$ denote the density of point $p$ in $B_j$. Since $(P,B_j)$ is $\varepsilon$-row-regular, we have $\sigma_j - \varepsilon \leq \sigma_j^{p} \leq \sigma_j + \varepsilon$ for all $p \in P$. So, 
    \[
    \norm{p_{B_{S}}}_1 + \norm{q_{B_{S}}}_1 = \sum_{j \in S} (\sigma_j^{p} + \tau_j) b_j \geq \sum_{j \in S} (\sigma_j + \tau_j - \varepsilon) b_j \geq (1-\varepsilon' - \varepsilon)|B_S|.
    \] 
    Consider $p^{*} \perp q$. Then, from the above bound and that $|B_S| \le 2wd/(1-\varepsilon'-\varepsilon)\le 3wd$ we have 
    \[
    \norm{p^{*}_{B_S}-\ov{q}_{B_S}}_1 = |B_S| - \norm{p_{B_{S}}}_1 - \norm{q_{B_{S}}}_1
    \leq (\varepsilon'+\varepsilon)|B_S| \leq 3 (\varepsilon'+\varepsilon) wd.
    \]
    \\
    Now, consider any $p \in P$ where $|p \cap q| \geq (\frac{1}{2} - \delta) wd$. Since $|(p \setminus p_{B_S}) \cap (q\setminus q_{B_S})| \le \min(|p \setminus p_{B_S}|,|q\setminus q_{B_S}| ) \le \sum_{j \not\in S} \tau_jb_j \leq \zeta  wd$,
    \snote{}
    
    so $|p_{B_S} \cap q_{B_S}| = |p \cap q| - |(p \setminus p_{B_S}) \cap (q\setminus q_{B_S})| \geq (\frac{1}{2} - \delta - \zeta) wd$. 
So we have
    \[
    \norm{p_{B_S}-\ov{q}_{B_S}}_1 \geq |p_{B_S} \cap q_{B_S}| \geq \left(\frac{1}{2}-\delta-\zeta\right)wd.
    \]
    So, if we run the \NNS algorithm with approximation factor
    $\frac{1/2-\delta-\zeta}{3\varepsilon'+3\varepsilon}\ge c,
    $
    we will return a point $p$ such that $\|p_{B_S}-\ov{q}_{B_S}\|_1 \leq c \cdot \min_{p^* \in P} \|p^{*}_{B_S}-\ov{q}_{B_S}\|_1 \leq (\frac{1}{2}-\delta-\zeta) wd$ and thus $|p \cap q| \leq (\frac{1}{2}-\delta)wd$.
\end{proof}

Now we are able to combine these lemmas to prove the algorithm guarnatees.

\begin{proof}[Proof of Theorem \ref{thm:ovAlgorithm}]
    Let $\zeta = 1/4$ and $\zeta' = \delta + 3\varepsilon$. Note that the approximation factor $c = \frac{1}{12 \varepsilon' + 12 \varepsilon} \leq \frac{1-2\delta-2\zeta}{6\varepsilon'+6\varepsilon}$ satisfies the requirement by Lemma~\ref{lem:case3ov}, and $c \geq  1/O(\delta)$.
    
    The dominating cost in both the space and preprocessing time of Algorithm~\ref{alg:approx-ov-fns-prep} comes from constructing and storing all \NNS data structures $D_{i,S}$, and by Theorem~\ref{thm:ANN} this takes $O(K 2^k (n^{1+o(1)} + dn))$ space and $O(K 2^k d n^{1+o(1)})$ preprocessing time. By Corollary~\ref{cor:regularity} we can bound $K 2^k$ by $\log n \cdot 2^{2^{O(\delta^{-4})}}$, giving a $O(n^{1+o(1)} + dn) \cdot 2^{2^{O(\delta^{-4})}}$ space bound and a $O(d n^{1+o(1)}) \cdot 2^{2^{O(\delta^{-4})}}$ preprocessing time bound. The dominating cost in the query time comes from querying an \NNS data structure $D_{i,S}$ for all $i \in [K]$, and by Corollary~\ref{cor:regularity} and Theorem~\ref{thm:ANN} this takes $O(K \cdot d n^{O(1/c) + o(1)}) \leq O(n^{O(\delta)+o(1)}d)\cdot 2^{2^{O(\delta^{-4})}}$ time. Finally, we can upper bound $2^{2^{\poly(1/\delta)}}$ by $n^{o(1)}$, since if $\delta < 1/\log\log\log n$, we can instead run the algorithm with a tighter approximation factor $2-\delta' = 2-1/\log\log\log n$, which only incurs an extra $n^{o(1)}$ factor in all the space and time bounds.

    It remains to prove the correctness of the algorithm. Consider the algorithm on each block $A_i$ of rows separately, and we apply Lemma~\ref{lem:cases}, \ref{lem:case1ov}, \ref{lem:case2ov}, and \ref{lem:case3ov} to $P_{A_i}$ and the partition $\{B_{i,j}\}_{j \in[k]}$. Note that our choice of parameters (see Table~\ref{tab:parameters_OV}) satisfy $\epsilon \leq \epsilon'$ and $\frac{\varepsilon}{2}+\zeta'\leq \frac{1}{4}(\varepsilon+\varepsilon') \zeta$, so one the three cases of Lemma \ref{lem:cases} must hold. In case 1, step 1(i) of the query algorithm is executed and $A_i$ is skipped entirely, which is correct by Lemma $\ref{lem:case1ov}$. In case 2, by Lemma $\ref{lem:case2ov}$, with high probability the random sampling of step 1(ii) returns a point $p$ with $|p \cap q| < (\frac{1}{2} - \delta) w d$, which is a correct $(2-\delta)$-approximate \OV solution because $(\frac{1}{2} - \delta) w d < (1 - \frac{1}{ 2 - \delta}) wd$. In case 3, the NNS query of step 1(iii) of the query algorithm returns a correct $(2-\delta)$-approximate \OV solution with high probability by Lemma $\ref{lem:case3ov}$. We conclude that the output of the algorithm is correct in all cases.
\end{proof}

%% file: FNS-algorithm.tex
\section{$(2-\delta)$-\FNS Algorithm}
\label{sec:fnsAlgorithm}
In this section, we present our full algorithm for $(2-\delta)$-approximate \FNS, thereby proving Theorem~\ref{thm:fnsAlgorithmIntro}. Similar to Section~\ref{sec:ovAlgorithm}, we present the online version (i.e., data structure).

\begin{theorem}\label{thm:fnsAlgorithm} For any integers $n, d \geq 1$ and any $\delta\in(0,1)$,
there exists a data structure for the online $(2-\delta)$-approximate \FNS problem using $O(n^{O(\sqrt{\delta})+o(1)}d)$ query time, $O(n^{1+o(1)}d^{O(1)}+nd)$ space, and $O(d n^{1+o(1)}d^{O(1)})$ preprocessing time.
\end{theorem}

\subsection{\FNS Algorithm Description}
In this section we describe the algorithm for $(2-\delta,\alpha)$-approximate \FNS (Def.~\ref{def:cAlphaFNS}). The $(2-\delta)$-\FNS problem can be solved by applying the algorithm for $(2-\delta,\alpha)$-\FNS via a binary search on $\alpha$, incurring an extra $\log d$ factor in the runtime. In this section we set the parameters as in Table~\ref{tab:parameters_FNS}.
\begin{table}[!ht]
\renewcommand{\arraystretch}{1.2}
\centering
    \caption{Choice of parameters for the \FNS algorithm.}
    \begin{tabular}{|c|c|c|c|}
    \hline
    {\bf Parameter} & $\varepsilon$ & $c$ & $\varepsilon'$  \\ \hline
    {\bf Value} & $0.01 \delta$ & $\frac{1}{100\sqrt{\delta} + 15 \epsilon' + 15 \epsilon}$ & $\sqrt{\delta}$  \\ \hline
        {\bf Parameter} & $r$ & $K$ & $k$ \\ \hline
    {\bf Value} & $20\sqrt{\delta}+3\varepsilon+3\varepsilon'$ & $\log_{1/\varepsilon}n \cdot \left(\tfrac{1}{\varepsilon}\right)^{2\varepsilon^{-4} \cdot 2^{2\varepsilon^{-4}}}$ & $2^{2\varepsilon^{-4}}$ \\ \hline
    \end{tabular}

    \label{tab:parameters_FNS}
\end{table}

The preprocessing algorithm for \FNS is identical to that of \OV (see Algorithm~\ref{alg:approx-ov-fns-prep}), but with slightly different parameters as listed in Table~\ref{tab:parameters_FNS}. Next we present the query algorithm for \FNS in Algorithm~\ref{alg:approx-fns-query}.
\begin{algorithm}[H] 
\caption{$(2-\delta,\alpha)$-\FNS Query} \label{alg:approx-fns-query} 
\begin{algorithmic}[1] 
\Statex \textbf{Stored:} A $(K,k)$-partition $\mathcal{P} = \{(A_i, B_{i,j})\}_{i \in [K], j \in [k]}$, a collection of densities $\sigma_{i,j}$ and data structures $D_{i,S}$ for all $i \in [K], j\in [k], S \subseteq [k]$. 
\Statex \textbf{Input:} A query $q \in \{0,1\}^{d}$ of weight $w_q d$. 
\Statex \textbf{Output:} A $p \in P$ that is a solution to $(2-\delta)$-approximate \FNS, or \textsc{Null} only if there is no point $p^* \in P$ such that $\|p^* - q\|_1 \geq 2 \alpha w d$.
\vspace{1em} 
\begin{enumerate}[label=\arabic*., leftmargin=2em] \item For each $i \in [K]$, compute $\tau_{i,j} := \frac{1}{|B_{i,j}|} \sum_{\ell \in B_{i,j}} q_\ell$ for all $j \in [k]$, and then: 
\begin{enumerate}[i)] 
\item If $\sum_{j \in  [k]} \max(0,\sigma_j + \tau_j - 1 - \varepsilon) \cdot |B_{i,j}| \geq  (1 - \alpha) w d$, continue to the next $i$.
\item Sample $O(\tfrac{\log n}{\varepsilon})$ random points from $A_i$. If any sampled point is a $(2-\delta)$-approximation, return it. 
\item Let $S_{\mathrm{mid}} := \{ j \in [k] \mid \tau_{i,j} + \sigma_{i,j} \in [1 - \varepsilon', 1 + \varepsilon'] \}$. Query $D_{i,S}$ with $\overline{q}$ restricted to the coordinates $\cup_{j \in S} B_{i,j}$. If the returned point is a $(2-\delta)$-approximation, return it. 
\end{enumerate} 
\item If no point has been returned yet, return \textsc{Null}. 
\end{enumerate} 
\end{algorithmic} 
\end{algorithm}

\subsection{Analysis}
Several proofs are omitted, but the analysis closely follows the analysis for the \OV algorithm in Section~\ref{sec:ovAlgorithm}. Refer to the complete version of the paper for the missing proofs. 
We first show that any input must fall into one of three cases corresponding to steps 1(i), 1(ii), and 1(iii) in Algorithm \ref{alg:approx-fns-query}. Next, we include an additional lemma showing that we can assume $\alpha \ge 1/2$. This assumption simplifies the bounding arguments in the remaining three lemmas, which prove correctness in each of these cases. Note that $S_{\mathrm{mid}}$ in this section plays a role analogous to that of $S$ in the \OV algorithm analysis.
\\
\\
As before, in the following four lemmas, let $P$ be a set of points over $\{0,1\}^{d}$ with weight $w_pd$, and let $B_1, \dots, B_k$ be a partition of $[d]$. For each $j \in [k]$, define density $\sigma_j := d(P,B_j)$, and size $b_j := |B_j|$. Let $q$ be a query point with weight $w_qd$, and for each $j \in [k]$, let $\tau_j$ denote the density of $q$ on $B_j$. 
Assume that $(P,B_j)$ is $\varepsilon$-row-regular with density $\sigma_j$ for all $j \in [k]$ and there exists a set $G\subseteq [d]$ of size at most $w_p\varepsilon d$ such that $(P,B_j\setminus G)$ is  $\varepsilon$-column-regular with density $\sigma_j$. Also, recall that we defined $w=(w_p+w_q)/2$.

\begin{lemma}[Generalized three cases]\label{lem:cases_general}
Given any $\varepsilon, \varepsilon' \in (0,1)$, let 
\begin{align*}
    S_{\mathrm{mid}} := &~ \{j \in [k] \mid \sigma_j + \tau_j \in  [1-\varepsilon', 1+\varepsilon']\}, \\
S_{\mathrm{big}} := &~ \{j \in [k] \mid \sigma_j + \tau_j > 2 - \varepsilon'\},\\
S_{\mathrm{other}} := &~ \{j \in [k] \mid \sigma_j + \tau_j \in [0,1 - \varepsilon'] \cup [1+\varepsilon',2-\varepsilon']\}
\end{align*}
Then for any $\alpha \in [0,1]$, and any $\zeta$ and $\zeta'$ that satisfy $8(\varepsilon+\zeta')<\varepsilon'\zeta $ and $\zeta'' > \varepsilon +\zeta'+\zeta +2\varepsilon'$, at least one of the following three cases must hold: 
\begin{itemize}
    \item \textbf{Case 1 (no solutions):} $\sum_{j \in  [k]} \max(0,\sigma_j + \tau_j - 1 - \varepsilon) \cdot b_j \geq  (1 - \alpha) w d$. 
\item \textbf{Case 2 (many approximate solutions):} $\sum_{i\in [k]} \sigma_j \tau_j b_j \leq \left(1 - (\frac{1}{2-\zeta'}) \alpha \right) w d$.
\item \textbf{Case 3 (boundary case):} $\sum_{j \in S_{\mathrm{other}}}(\sigma_j+\tau_j)b_j \le  \zeta wd$ and $(1-\alpha -\zeta'')wd \le |B_{S_{\mathrm{big}}}| \le (1-\alpha +\zeta'')wd$.
\end{itemize}
\end{lemma}

\begin{lemma}\label{lem:alpha_lower_bound}
    Fix any approximation factor $c \geq 1$. If we can construct a data structure for the $(c,\alpha')$-\FNS problem for all $\alpha' \ge c/3$, then we can also solve the $(c,\alpha)$-\FNS problem for any $\alpha \in [0,1]$ with the same runtime.
\end{lemma}
\begin{proof}
Consider any $\alpha \in [0,1]$, and consider a fixed instance of the $(c,\alpha)$-\FNS problem with dataset $P$ and query $q$. Wlog assume that there exists $p^* \in P$ such that $\|p^* - q\|_1 \geq \alpha (w_p + w_q) d$.

    Let $p_0$ be an arbitrary point in $P$. If there is a $p \in P$ such that $\norm{p_0-p}_1 \ge \frac{2}{c}\alpha (\norm{q}_1+\norm{p^*}_1)$, then either $p_0$ or $p$ is a correct answer to the $(c,\alpha)$-approximate \FNS problem. If $\norm{p_0-q}_1 \ge \frac{1}{c}\alpha (\norm{q}_1+\norm{p^*}_1)$, then $p_0$ is a correct answer.
    
    So, suppose that for any $p \in P$, we have $\norm{p_0-p}_1 \le \frac{2}{c}\alpha (\norm{q}_1+\norm{p^*}_1)$ and that $\norm{p_0-q}_1 \le \frac{1}{c}\alpha (\norm{q}_1+\norm{p^*}_1)$. Consider a modified dataset $P' := \{p\oplus p_0 : p \in P\}$. Also let $q':=q\oplus p_0$ and ${p^*}' := p^* \oplus p_0$. Note that $\norm{q'}_1 < \frac{1}{c}\alpha (\norm{q}_1+\norm{p^*}_1)$ and $\norm{{p^*}'}_1 < \frac{2}{c}\alpha (\norm{q}_1+\norm{p^*}_1)$. Define 
    \[\alpha' := \frac{\norm{q'-{p^{*}}'}_1}{\norm{q'}_1+\norm{{p^*}'}_1}= \frac{\norm{q-p^{*}}_1}{\norm{q'}_1+\norm{{p^*}'}_1} \ge \frac{\norm{q-p^{*}}_1}{\frac{3}{c}\alpha (\norm{q}_1+\norm{p^*}_1)} \ge \frac{c}{3}\]
We can build the provided data structure for $(c,\alpha')$-\FNS on $P'$ and find a $p' \in P$ such that $\norm{q'-p'}_1 \ge \frac{1}{c}\alpha' (\norm{q'}_1+\norm{{p^*}'}_1)$. Let $p = p' \oplus p_0$. We then have that 
\begin{align*}
    \norm{p-q}_1 &=\norm{q'-p'}_1 \ge \frac{1}{c}\alpha' (\norm{q'}_1+\norm{{p^*}'}_1)=\frac{1}{c}(\norm{q'-{p^*}'}_1)\\
    &= \frac{1}{c}(\norm{q-{p^*}}_1) \ge \frac{1}{c}\alpha (\norm{q}_1+\norm{p^*}_1),
\end{align*}
as desired.
\end{proof}

\begin{lemma}[Case 1 for \FNS]\label{lem:case1fns}
    If $\sum_{j \in  [k]} \max(0,\sigma_j + \tau_j - 1 - \varepsilon) \cdot b_j \geq  (1 - \alpha) w d$, then there is no point $p \in P$ such that $\norm{p-q}_1 \ge \alpha \cdot 2wd$.
\end{lemma}

\begin{lemma}[Case 2  for \FNS]\label{lem:case2fns}
    Let $\zeta' \ge  \delta+24\varepsilon$ and $\alpha \ge 1/3$. If $\sum_{i\in [k]} \sigma_j \tau_j b_j \leq \left(1 - (\frac{1}{2-\zeta'}) \alpha \right) w d$, then sampling $O(\frac{\log n}{\varepsilon})$ random points from $P$ returns at least one point $p \in P$ such that $\norm{p-q}_1 \ge \frac{\alpha}{2-\delta}\cdot 2wd$ with high probability.
\end{lemma}

\begin{lemma}[Case 3 for \FNS]\label{lem:case3fns}
    Define $S_{\mathrm{mid}}, S_{\mathrm{big}}, S_{\mathrm{other}}$ as in Lemma \ref{lem:cases_general}. Let $c = \frac{1/4-\delta-\zeta-\zeta''}{\zeta''+3\varepsilon'+3\varepsilon}$ and $r = \zeta''+3\varepsilon+3\varepsilon'$. If $\sum_{j \in S_{\mathrm{other}}} (\tau_j+\sigma_j )b_j \leq \zeta wd$ and $(1-\alpha -\zeta'')wd \le |B_{S_{\mathrm{big}}}| \le (1-\alpha +\zeta'')wd$, then querying the $(c, r)$-\NNS data structure built on the coordinates $B_{S_{\mathrm{mid}}}$ with query $\ov{q}_{B_{S_{\mathrm{mid}}}}$ returns a point $p \in P$ such that $\norm{p-q}_1 \ge \frac{\alpha}{2-\delta}\cdot 2wd$ if there exists a $p^* \in P$ such that $\norm{p^*-q}_1 \ge \alpha\cdot 2wd$.
\end{lemma}

\begin{proof}[Proof of Theorem \ref{thm:fnsAlgorithm}]
    Let $\zeta = 10\sqrt{\delta}$, $\zeta' = \delta + 24\varepsilon$, $\zeta''=20\sqrt{\delta}$. Note that the \NNS approximation factor $c = \frac{1}{100\sqrt{\delta} + 15 \epsilon' + 15 \epsilon} \leq \frac{1/4-\delta-\zeta-\zeta''}{\zeta''+3\varepsilon'+3\varepsilon}$ satisfies the requirement by Lemma~\ref{lem:case3ov}, and $c \geq 1/O(\sqrt{\delta})$. 
    
    The space and runtimes of the algorithm follow directly from Corollary~\ref{thm:regularity} and Theorem~\ref{thm:ANN} in a similar way as in Theorem~\ref{thm:ovAlgorithm}. 
    
    It remains to prove correctness. Note that our choice of parameters (see Table~\ref{tab:parameters_FNS}) satisfy $8(\varepsilon+\zeta')<\varepsilon'\zeta $ and $\zeta'' > \varepsilon +\zeta'+\zeta +2\varepsilon'$, so one of the three cases of Lemma \ref{lem:cases_general} must hold. Using Lemma \ref{lem:alpha_lower_bound}, we can assume $\alpha \ge 1/3$. In case 1, step 1(i) of the query algorithm is executed, which is correct by Lemma $\ref{lem:case1fns}$. In case 2, step 1(ii) returns a correct answer with high probability by Lemma $\ref{lem:case2fns}$. In case 3, step 1(iii) of the query algorithm returns a correct answer with high probability by Lemma $\ref{lem:case3fns}$. We conclude that the output of the algorithm is correct in all cases.
\end{proof}